\documentclass{article}
\usepackage[T1]{fontenc}
\usepackage{spconf,amsmath,amssymb,graphicx,booktabs,url,xcolor}

\makeatletter
\renewcommand\subsection{\@startsection{subsection}{2}{\z@}%
  {-3.25ex\@minus -.2ex}{1.5ex}%
  {\normalfont\large\bfseries}}
\makeatother

\title{REVEAL TIME DISTRIBUTION DISTILLATION: ACCELERATING MASKED DIFFUSION TEXT TO SPEECH}

\name{\makebox[0.46\textwidth][c]{Akash Paswan}%
\makebox[0.46\textwidth][c]{Srinivasan Umesh}}
\address{SPRING Lab, Indian Institute of Technology, Madras, India\\
\makebox[0.46\textwidth][c]{akashpaswan.iitkgp@gmail.com}%
\makebox[0.46\textwidth][c]{umeshs@ee.iitm.ac.in}}

\newcommand{\KL}{D_{\mathrm{KL}}}

\begin{document}
\ninept
% Use the template's zero natural paragraph skip without elastic stretching.
\setlength{\parskip}{0pt}
% Keep the template's paired columns flush at the bottom of the text area.
\flushbottom
\maketitle

\begin{abstract}
Masked discrete diffusion text-to-speech predicts neural codec tokens in
parallel, but few-call inference forces irreversible decisions before their
context is fully resolved. We develop reveal-time distribution distillation
(RTD), which extracts cell-specific targets from a full refinement trajectory
for a low-rank few-call adapter. A frozen 32-call teacher and the student share a
stage-matched corrupted ground-truth canvas. Each masked cell learns the
teacher's soft posterior at its own reveal event. On OmniVoice, RTD reduces
LibriSpeech-PC WER from 2.332\% to 1.604\% at eight calls and from 7.733\% to
2.318\% at four. It retains 3.360$\times$ and 5.819$\times$ speedups at eight
and four calls with the original sampler. Matched controls support reveal-time
posterior supervision and cell-specific reveal times.
Paired analysis localizes the correction to difficult decisions, and the
English-trained adapters also improve Hindi and Tamil synthesis.
\end{abstract}


\section{Introduction}
\label{sec:introduction}

Masked generative audio models synthesize speech by iteratively filling a grid
of neural codec tokens~\cite{borsos2023soundstorm}. Recent masked discrete
diffusion TTS systems use this parallel process for text-conditioned
synthesis~\cite{wang2024maskgct,zhu2026omnivoice}. It avoids strictly
left-to-right generation, but high-quality synthesis can still require many
Transformer evaluations. Fewer calls reduce latency while forcing each call
to finalize larger token groups from less refined context.

The central difficulty in the confidence-ranked decoder studied here is the
timing of categorical commitment. It reveals selected cells after every call, and their
assigned categories are not revised. With only four or eight calls, some
cells become permanent before later context can resolve their ambiguity. An
incorrect early token then conditions subsequent predictions. This differs
from accelerating continuous flow-matching TTS by pruning solver steps
~\cite{zheng2025fastf5}. A masked discrete decoder must also decide which
categorical predictions are ready to become final.

We develop \emph{reveal-time distribution distillation} (RTD) for
multi-codebook TTS to move this
missing refinement into training. A frozen full-call teacher starts from the
same stage-matched corrupted ground-truth canvas as the few-call student. For
each masked cell, RTD records the soft teacher posterior immediately before
that cell is revealed. Different cells therefore learn from different future
calls. A small LoRA adapter learns these asynchronous targets while the base
model, confidence schedule, and inference sampler remain unchanged.

We instantiate RTD on OmniVoice~\cite{zhu2026omnivoice}, whose multilingual
multi-codebook decoder exposes cell-level reveal trajectories. OmniVoice
serves as the experimental backbone, while the contribution is reveal-time
supervision for masked discrete TTS. At equal call budgets, RTD improves
four-call and eight-call synthesis on two English benchmarks without changing
the sampler. Matched ablations test reveal-time posterior supervision and
cell-specific timing. Paired analysis locates the correction across calls and
codebooks, and English-only adapters retain the improvement in Hindi and Tamil.

\section{Methodology}
\label{sec:method}

RTD converts a full refinement trajectory into cell-specific supervision. At
student stage $s$, we construct a stage-matched corrupted ground-truth canvas
$x_s$. Training cycles through all $N$ stages, and the student predicts every
remaining cell once. Starting from the same canvas, a frozen teacher follows
its ordinary 32-call schedule. For each
masked cell $i$, we record its reveal call $r_i$ and the soft posterior
$q_i^{(r_i)}$ immediately before commitment. The teacher is discarded after
training.

\subsection{Why fewer unmasking calls are difficult}

Let $z\in\{1,\ldots,V\}^{Q\times T}$ be the acoustic-token matrix: $Q=8$
residual-vector-quantization (RVQ) codebooks, $T$ time frames, and $V$ token
categories. A \emph{cell} is one codebook and time coordinate $i=(c,t)$. For an
$N$-call decoder, $x_s$ is the partly filled matrix before call $s+1$ and $M_s$
is the set of still-masked cells. Each call predicts these cells, ranks their
confidence, and commits a prescribed fraction. The cumulative committed
fraction after call $k$ is
\begin{equation}
 a_N(k)=\frac{\delta(k/N)}{1+(\delta-1)(k/N)},\qquad \delta=0.1,
 \label{eq:schedule}
\end{equation}
where $\delta$ is OmniVoice's inherited shift and $a_N(0)=0$. Call $k$
therefore commits approximately $a_N(k)-a_N(k-1)$ of the initial masks.
Committed token identities are never revised. Reducing $N$ makes each
commitment group larger. It does not merely shorten a continuous trajectory.

\begin{figure*}[t]
  \centering
  \begin{minipage}[c]{0.38\textwidth}
    \centering
    \includegraphics[width=\linewidth,trim=0 0 280bp 0,clip]{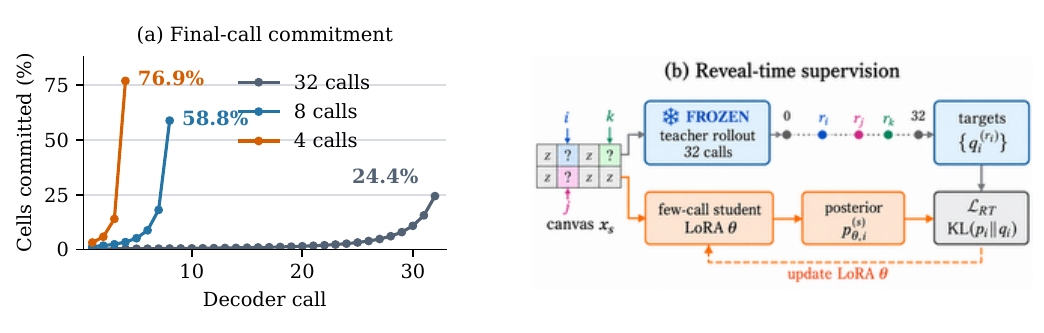}
  \end{minipage}\hfill
  \begin{minipage}[c]{0.60\textwidth}
    \centering
    \includegraphics[width=\linewidth]{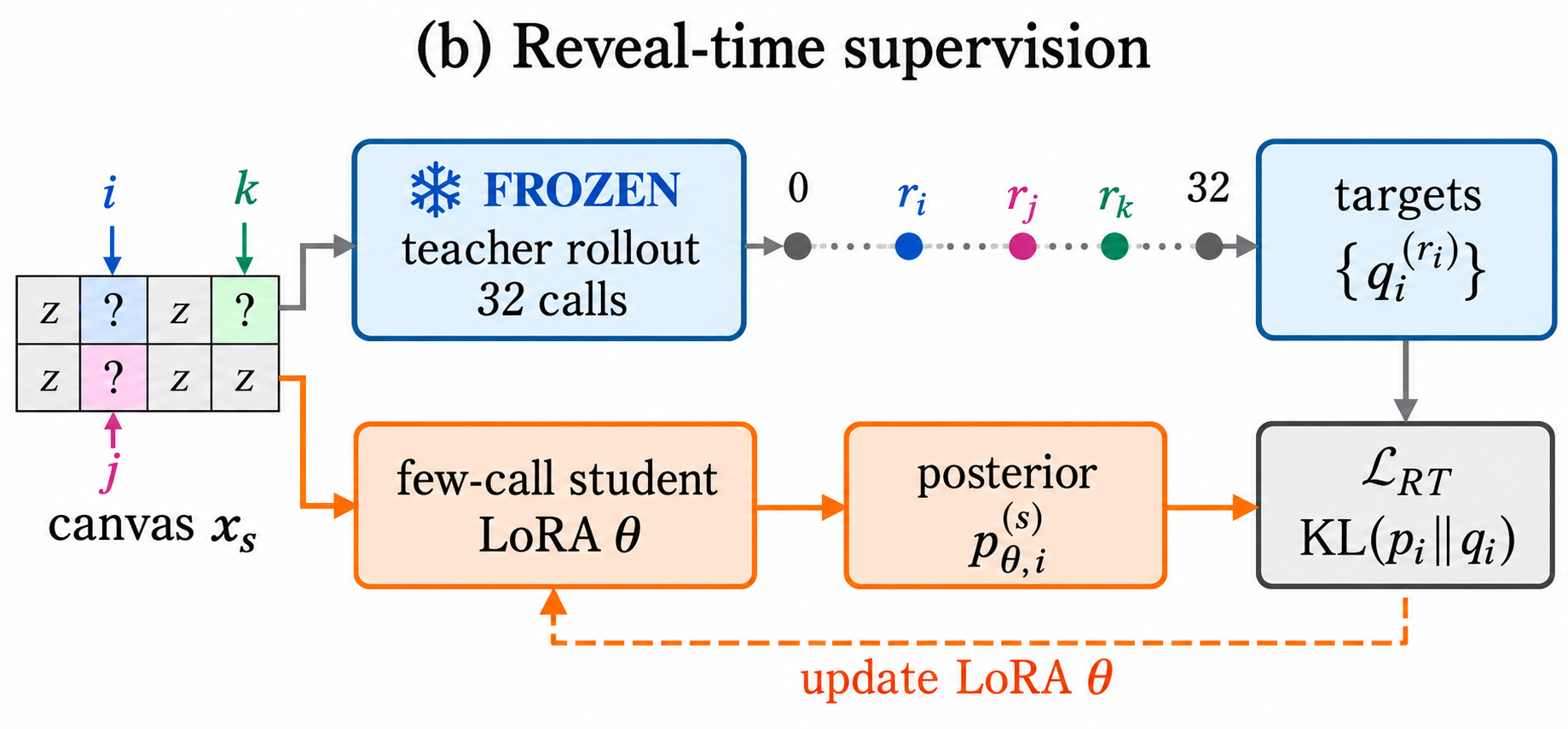}
  \end{minipage}
  \caption{Overview of RTD. (a) Fewer calls concentrate more irreversible
  commitments in each update, culminating in a larger final-call group.
  (b) A frozen teacher and few-call student share one stage-matched canvas.
  Colored reveal events cache cell-specific posteriors, and reverse KL updates
  only the LoRA student. The teacher is removed at inference.}
  \label{fig:method}
\end{figure*}

\subsection{Asynchronous reveal-time targets}

RTD uses the teacher's ordinary confidence-ranked reveal order as a signal
for when context becomes informative. If two cells are committed at teacher
calls 6 and 19, a single student prediction from $x_s$ matches their call-6
and call-19 distributions, respectively (Fig.~\ref{fig:method}(b)).

At training stage $s\in\{0,\ldots,N-1\}$, each ground-truth cell is retained
with probability $a_N(s)$ and otherwise masked, producing $x_s$ and $M_s$.
Thus training uses corrupted ground-truth canvases. Starting from \emph{that
same canvas}, the frozen teacher completes a 32-call rollout. For masked cell
$i$, let $r_i\in\{1,\ldots,32\}$ be the call when the teacher reveals it and
$q_i^{(r_i)}$ its categorical posterior immediately before commitment. The
student, with LoRA parameters $\theta$, predicts $p_{\theta,i}^{(s)}$ from
$x_s$. We minimize
\begin{equation}
\mathcal{L}_{\mathrm{RT}}
=\sum_{c=1}^{Q}\tilde\omega_c
\frac{1}{|M_s^{c}|}\sum_{i\in M_s^{c}}
\tau^2\KL\!\left(
 p_{\theta,i}^{(s,\tau)}\,\|\,q_{i}^{(r_i,\tau)}
\right),
\label{eq:reveal-kd}
\end{equation}
Here $M_s^c$ contains the masked cells in codebook $c$,
$\tilde\omega_c$ is its normalized OmniVoice loss weight, and superscript
$\tau$ means probabilities softened by temperature $\tau$. The KL direction
is student to teacher. At initialization, the same-canvas posterior
$q_i^{(0)}$ equals the student posterior because both share the base weights.
Same-state distillation therefore supplies no initial gradient. Reveal-time
targets add later context, with a potentially different $r_i$ for every cell.

We add a weak same-canvas anchor to limit drift,
\begin{equation}
\mathcal{L}_{\mathrm{A}}=\sum_{c=1}^{Q}\tilde\omega_c
\mathbb{E}_{i\in M_s^c}\!\left[
\KL(p_{\theta,i}^{(s,1)}\|q_i^{(0,1)})\right],
\end{equation}
where $q_i^{(0,1)}$ is the initial teacher posterior at temperature one. The
total objective is
\begin{equation}
\mathcal{L}=(1-\beta)\lambda\mathcal{L}_{\mathrm{RT}}
+\beta\mathcal{L}_{\mathrm{A}}.
\label{eq:objective}
\end{equation}
Here $\lambda$ scales the reveal-time loss and $\beta$ mixes the anchor. We use
$\tau=2$, $\lambda=0.7$, and $\beta=0.1$, giving
$0.63\mathcal{L}_{\mathrm{RT}}+0.10\mathcal{L}_{\mathrm{A}}$.

\subsection{Parameter-efficient student and inference}

Only rank-8 LoRA~\cite{hu2021lora} modules on query/value projections in the
final eight Transformer layers are optimized. This adds 327,680 trainable
parameters, or 0.054\% of the 612,577,280-parameter backbone. All base and
teacher weights are frozen. Separate four-call and eight-call adapters match
their distinct corruption stages. At inference the teacher is
removed, and the original confidence ordering, RVQ penalty, Gumbel
perturbation, $t_{\mathrm{shift}}=0.1$, and hard-token loop run for exactly $N$
calls.

\section{Experiments}
\label{sec:experiments}

\subsection{Experimental protocol}
\label{sec:protocol}

\textit{Models and training.}
OmniVoice initializes both the frozen 32-call teacher and the
few-call student. We train separate 8- and 4-call rank-8 LoRA adapters on a
fixed 50-h subset of LibriSpeech~\cite{panayotov2015librispeech}
train-clean-100 for 2,000 BF16 updates and
select checkpoints on disjoint dev-clean data. Training uses five A6000s,
a 2,048-token batch budget (at most eight utterances/GPU), and LoRA learning rate
$2\!\times\!10^{-5}$. OmniVoice-$N$ is the unadapted control run with the same
$N$-call sampler. An equal-call comparison therefore changes only the adapter.

\textit{Evaluation.}
We evaluate LibriSpeech-PC~\cite{zhu2026omnivoice} (1,127 pairs) and
Seed-TTS-en~\cite{anastassiou2024seedtts} (1,088 pairs). WER/CER use
Faster-Whisper large-v3~\cite{radford2022whisper,klein2023fasterwhisper}.
SIM uses WavLM-large representations~\cite{chen2021wavlm} with an
ECAPA-TDNN encoder~\cite{desplanques2020ecapa}. UTMOS uses UTMOS22
strong~\cite{saeki2022utmos}. NFE denotes decoder function evaluations.
Four/eight-call comparisons average three matched
inference seeds per checkpoint, with one training run per configuration.
RTF is the median of 100 synchronized batch-one trials on one A6000 after five
warm-ups using a 6-s prompt and 20-s target. Model loading is excluded. Timing
uses one fixed prompt per language. MaskGCT/F5-TTS durations are fixed only for
timing. Quality uses their original settings. Hindi/Tamil WER/CER use
Indic-Conformer-600M~\cite{indicconformer}. The other metrics use the English
protocol. IndicF5 and Sooktam-2 use 32 sampling steps.

\begin{table*}[t]
\centering
\caption{Quality versus compute comparison. Four/eight-call OmniVoice and RTD values
average three inference seeds. WER/CER are percentages. RTF follows the controlled
protocol in Sec.~\ref{sec:protocol}. External systems use the same frozen
manifests and evaluators for quality. RTF uses a separate fixed-duration test.}
\label{tab:main}
\fontsize{9}{10.1}\selectfont
\setlength{\tabcolsep}{0.65pt}
\renewcommand{\arraystretch}{1.06}
\begin{tabular*}{\textwidth}{@{\extracolsep{\fill}}lrrr@{\hspace{4pt}}rrrr@{\hspace{4pt}}rrrr@{}}
\toprule
& & & & \multicolumn{4}{c}{LibriSpeech-PC test-clean} &
\multicolumn{4}{c}{Seed-TTS-en test-en} \\
\cmidrule(lr){5-8}\cmidrule(lr){9-12}
System & \#Param. & NFE & RTF$\downarrow$ & WER$\downarrow$ & CER$\downarrow$ &
SIM$\uparrow$ & UTMOS$\uparrow$ & WER$\downarrow$ & CER$\downarrow$ & SIM$\uparrow$ & UTMOS$\uparrow$ \\
\midrule
OmniVoice      & 613M & 32 & 0.069 & 1.526 & 0.457 & 0.733 & 4.291 & 1.571 & 0.707 & 0.742 & 3.908 \\
OmniVoice      & 613M & 16 & 0.037 & 1.734 & 0.564 & 0.731 & 4.261 & 1.420 & 0.554 & 0.739 & 3.880 \\
OmniVoice      & 613M & 8  & 0.020 & 2.332 & 0.966 & 0.723 & 4.123 & 1.881 & 0.819 & 0.730 & 3.752 \\
\quad+ RTD (ours) & 613M & 8  & 0.021 & \textbf{1.604} & \textbf{0.481} & 0.720 & \textbf{4.254} & \textbf{1.421} & \textbf{0.561} & 0.728 & \textbf{3.847} \\
OmniVoice      & 613M & 4  & 0.012 & 7.733 & 4.827 & 0.662 & 3.462 & 5.167 & 2.924 & 0.681 & 3.283 \\
\quad+ RTD (ours) & 613M & 4  & 0.012 & \textbf{2.318} & \textbf{0.996} & \textbf{0.707} & \textbf{3.993} & \textbf{2.132} & \textbf{0.963} & \textbf{0.706} & \textbf{3.549} \\
\addlinespace[1pt]
MaskGCT & 1048M & 50 & 0.644 & 2.472 & 0.926 & 0.692 & 3.917 &
1.997 & 0.873 & 0.713 & 3.560 \\
F5-TTS & 337M & 32 & 0.094 & 2.162 & 0.767 & 0.654 & 3.864 &
1.800 & 0.759 & 0.669 & 3.673 \\
\bottomrule
\end{tabular*}
\end{table*}

\begin{figure*}[t]
  \centering
  \includegraphics[width=0.90\textwidth]{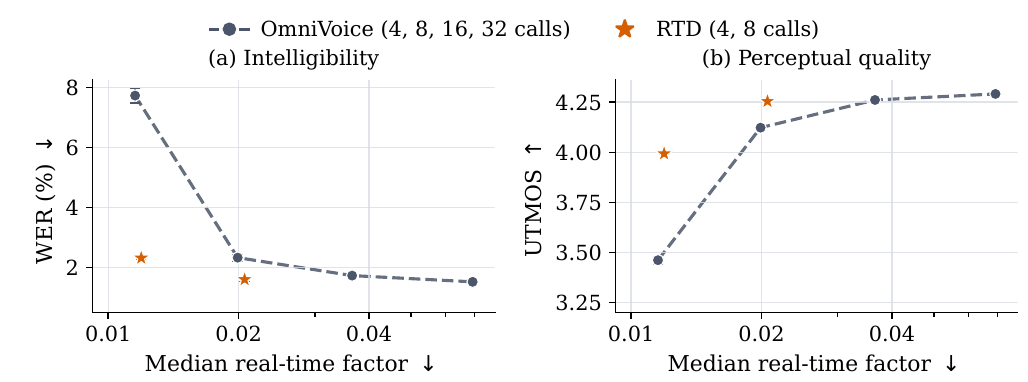}
  \caption{LibriSpeech-PC quality versus compute frontier. Within each legend group,
  call budgets increase from left to right. Orange stars improve on the gray
  points at the same call budget without adding inference calls.}
  \label{fig:pareto}
\end{figure*}

\subsection{Quality at the same inference budget}

Table~\ref{tab:main} compares RTD with unadapted OmniVoice at \emph{the same}
four or eight calls, isolating adaptation from call reduction. RTD cuts WER
by 24\% to 70\% across both English sets and budgets. UTMOS improves, while SIM
is nearly unchanged at eight calls and improves at four.
Figure~\ref{fig:pareto} shows the resulting quality versus compute advantage,
with a small adapter latency overhead.

The teacher is absent at inference. RTD therefore retains
3.360$\times$ and 5.819$\times$ speedups over OmniVoice-32 at eight and four
calls, respectively.
Paired hierarchical-bootstrap WER intervals exclude zero for all four
equal-call English comparisons. Larger relative gains at four calls agree
with the proposed failure mode because each call commits more unresolved cells.

\subsection{Mechanism: where does RTD correct decisions?}

Waveform metrics cannot show which token decisions RTD changes. On identical
held-out canvases and masks, we compare OmniVoice-$N$ and RTD-$N$ with each
cell's reveal-time teacher posterior. Lower reverse KL means closer agreement
after future refinement. RTD lowers it by about 11\% at both budgets. The
mechanism predicts concentrated corrections on hard early cells, not a uniform
shift, which motivates tests by stage, codebook, and reveal delay.

\noindent\begin{minipage}{\columnwidth}
\vspace*{0.45\baselineskip}
\refstepcounter{table}
\textbf{Table~\thetable.} Does RTD correct hard early decisions? Cells are grouped by
OmniVoice-to-teacher KL before RTD. Q1/Q4 are the easiest/hardest quartiles.
``Closer'' is the percentage with reduced KL.
\label{tab:hard-cells}
\par\smallskip
\centering
\setlength{\tabcolsep}{1.5pt}
\begin{tabular*}{\columnwidth}{@{\extracolsep{\fill}}rrrrrr@{}}
\toprule
Calls & Group & OV KL & RTD KL & Drop$\uparrow$ & Closer$\uparrow$ \\
\midrule
8 & Q1 & 1.931 & 1.849 & 4.260\% & 61.250\% \\
8 & Q4 & 11.931 & 10.333 & \textbf{13.400\%} & \textbf{80.480\%} \\
4 & Q1 & 2.116 & 2.003 & 5.330\% & 63.700\% \\
4 & Q4 & 12.457 & 10.855 & \textbf{12.860\%} & \textbf{80.090\%} \\
\bottomrule
\end{tabular*}
\end{minipage}
\par\vspace{0.35\baselineskip}

Table~\ref{tab:hard-cells} groups cells by \emph{unadapted} OmniVoice KL, so RTD
cannot define favorable cases. Q4 reductions are more than twice those in Q1
at both budgets, and about 80\% of Q4 cells move closer to the teacher. RTD
therefore targets decisions where the base few-call decoder most lacks future
context.

% The hard-cell table must be declared first to preserve table numbering.
\begin{figure*}[!t]
  \centering
  \includegraphics[width=\textwidth]{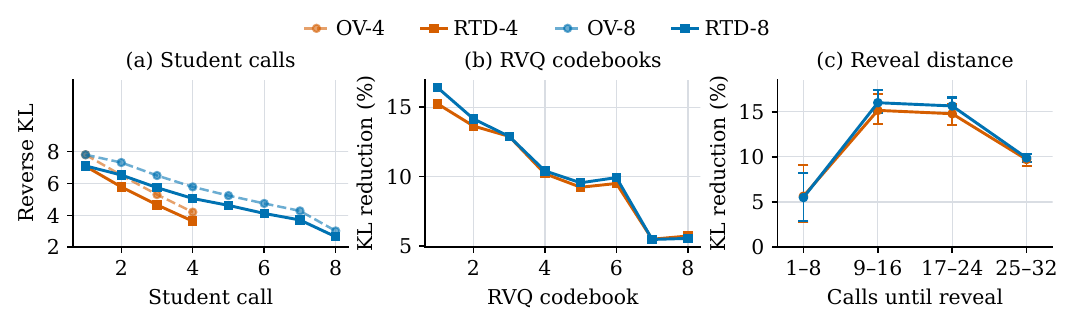}
  \caption{Mechanism evidence for reveal-time correction. Panel (a) reports
  reverse KL by student call. Panels (b) and (c) report KL
  reduction by RVQ codebook and remaining teacher calls, with 95\%
  utterance-cluster intervals in (c).}
  \label{fig:trajectory}
  \vspace{1.5mm}
  \refstepcounter{table}
{\raggedright\textbf{Table~\thetable.} Cross-lingual transfer after English-only
RTD training. Quality metrics are three-seed means. WER/CER are percentages.\par}
\label{tab:indic}
\begingroup
\centering
\fontsize{9}{10.1}\selectfont
\setlength{\tabcolsep}{1.6pt}
\renewcommand{\arraystretch}{0.96}
\begin{tabular*}{\textwidth}{@{\extracolsep{\fill}}lrrrrrr@{}}
\toprule
System & NFE & RTF$\downarrow$ & WER$\downarrow$ & CER$\downarrow$ & SIM$\uparrow$ & UTMOS$\uparrow$ \\
\midrule
\multicolumn{7}{@{}l}{\textit{Hindi}} \\
OmniVoice-32 & 32 & 0.085 & 9.310 & 2.330 & 0.782 & 3.571 \\
OmniVoice-8 & 8 & 0.024 & 11.620 & 3.620 & 0.767 & 3.285 \\
\quad+ RTD-8 (ours) & 8 & 0.025 & \textbf{9.960} & \textbf{2.650} & \textbf{0.773} & \textbf{3.469} \\
OmniVoice-4 & 4 & 0.014 & 23.020 & 11.480 & 0.705 & 2.593 \\
\quad+ RTD-4 (ours) & 4 & 0.014 & \textbf{14.490} & \textbf{5.630} & \textbf{0.744} & \textbf{2.981} \\
IndicF5 & 32 & 0.576 & 9.160 & 2.330 & 0.669 & 3.330 \\
Sooktam-2 & 32 & 0.497 & 9.970 & 3.120 & 0.781 & 3.139 \\
\midrule
\multicolumn{7}{@{}l}{\textit{Tamil}} \\
OmniVoice-32 & 32 & 0.080 & 22.270 & 4.120 & 0.795 & 3.293 \\
OmniVoice-8 & 8 & 0.022 & 27.850 & 6.360 & 0.781 & 2.926 \\
\quad+ RTD-8 (ours) & 8 & 0.023 & \textbf{23.850} & \textbf{4.850} & \textbf{0.790} & \textbf{3.212} \\
OmniVoice-4 & 4 & 0.013 & 46.370 & 17.590 & 0.716 & 2.142 \\
\quad+ RTD-4 (ours) & 4 & 0.013 & \textbf{30.630} & \textbf{8.320} & \textbf{0.768} & \textbf{2.747} \\
IndicF5 & 32 & 0.826 & 23.160 & 4.440 & 0.797 & 2.801 \\
Sooktam-2 & 32 & 0.475 & 24.290 & 6.110 & 0.797 & 2.741 \\
\bottomrule
\end{tabular*}
\par\smallskip
{\fontsize{9}{10}\selectfont\urlstyle{same}\raggedright
Indic test sets: \url{https://github.com/ArigalaAdarsh/IndicTestSets}.\par
English WER/CER ASR: \url{https://huggingface.co/Systran/faster-whisper-large-v3}.
\par Hindi/Tamil WER/CER ASR:
\url{https://huggingface.co/ai4bharat/indic-conformer-600m-multilingual}.\par}
\endgroup

\end{figure*}

Figure~\ref{fig:trajectory} tests the mechanism along three axes. Lower KL at
every student call in panel (a) shows a process correction, not only a better
endpoint. Panel (b) locates it across all RVQ layers. Panel (c) shows the
largest reductions for cells withheld another 9 to 24 teacher calls. RTD thus
transfers later refinement throughout the few-call trajectory and concentrates
it on context-dependent decisions.

\subsection{Cross-lingual transfer and external comparison}

We apply each English-only adapter unchanged to Hindi and Tamil to test
transfer within OmniVoice's multilingual decoder. At matched calls,
Table~\ref{tab:indic} shows gains in all four metrics with nearly unchanged
RTF. Four-call WER falls by about 37\% in Hindi and 34\% in Tamil. This shows
that the English-trained few-call correction transfers to two languages
already supported by the multilingual decoder.

MaskGCT~\cite{wang2024maskgct}, F5-TTS~\cite{chen2024f5tts},
IndicF5~\cite{indicf5}, and Sooktam-2~\cite{sooktam2} establish cross-family
competitiveness, while equal-call OmniVoice pairs isolate RTD's effect. RTD-8
improves every English quality metric over both external systems at lower RTF.
It also gives the highest UTMOS among the two Indic-native external systems,
with competitive intelligibility and similarity.

\subsection{Ablation: what supervision matters?}
\par\smallskip
\begingroup
\refstepcounter{table}
\textbf{Table~\thetable.} Eight-call Seed-TTS-en ablations (three-seed means).
Data, LoRA, sampler, and training budget are matched.
\label{tab:ablation}
\par\smallskip
\centering
\setlength{\tabcolsep}{2.0pt}
\begin{tabular}{lrrrr}
\toprule
Configuration & WER$\downarrow$ & CER$\downarrow$ & SIM$\uparrow$ & UTMOS$\uparrow$ \\
\midrule
No adaptation & 1.881 & 0.819 & \textbf{0.730} & 3.752 \\
Hard-label fine-tuning & 2.281 & 1.039 & 0.719 & 3.838 \\
Global Future KD & 1.662 & 0.691 & 0.723 & 3.704 \\
RTD, no anchor & 1.482 & 0.583 & 0.729 & \textbf{3.854} \\
Full RTD & \textbf{1.421} & \textbf{0.561} & 0.728 & 3.847 \\
\bottomrule
\end{tabular}
\par\smallskip
\endgroup

All controls match Sec.~\ref{sec:protocol}, use the eight-call sampler, and
infer without the teacher. The loss coefficient is 0.63 and the anchor is
0.10 unless removed.

\textit{Why use reveal-time distributions?} Hard-label fine-tuning uses
ground-truth codec-token cross-entropy. Unlike one codec index, RTD transfers
a complete posterior after later context. Full RTD improves all four metrics
over this direct token-supervision control, supporting reveal-time posterior
targets.

\textit{Why is reveal time cell-specific?} Global Future KD uses the rounded
median reveal call $K$ for every cell. Its WER/CER gain shows that future
context helps. Full RTD improves all metrics further with each cell's $r_i$,
showing that timing also matters.

\textit{How much comes from the anchor?} No-anchor RTD retains most WER/CER
gain. The anchor supplies the final WER/CER gain with similar SIM and UTMOS. Thus
reveal-time targets remain the primary signal.

\section{Conclusion}

Masked discrete diffusion TTS degrades at low call budgets because codec cells
become final before their context is resolved. RTD transfers the missing
refinement during training. A frozen full-call teacher supplies each cell's
reveal-time posterior to a LoRA student while preserving the original sampler.
RTD improves four-call and eight-call OmniVoice on two English tests, and the
English-only adapters retain gains in Hindi and Tamil. Ablations support
reveal-time posterior supervision and cell-specific timing. Paired analysis
locates the correction across calls and codebooks, especially for
later-revealed cells. By indexing supervision at each cell's reveal event,
RTD converts teacher-only future refinement into a deployable few-call
correction without changing the decoder or sampler.

% ICASSP permits four content pages plus a fifth references-only page.
% Flush all figures before starting the bibliography.
\clearpage
% Related reveal-time distillation work is retained in the references.
\nocite{deschenaux2025sdtt,cheng2026vocalnetmdm}
\bibliographystyle{IEEEbib}
\bibliography{strings,refs}

\end{document}